\documentclass[runningheads]{llncs}
\usepackage[T1]{fontenc}
\usepackage{enumitem}
\setlist[itemize]{noitemsep, topsep=0pt}

\usepackage[normalem]{ulem}
\usepackage{overpic,color}
\usepackage{tikz}
\usepackage{pgfplots}
\usepackage[skins]{tcolorbox}
\pgfplotsset{compat=1.8}
\usepgfplotslibrary{statistics}
\usepackage{pgfplotstable}

\usepackage{wrapfig}

\usepackage[hidelinks]{hyperref}

\usepackage{pifont}
\usepackage{algorithm}
\usepackage{algpseudocode}
\usepackage{graphicx}
\usepackage{textcomp}
\usepackage{adjustbox}
\usepackage{booktabs}
\usepackage{float}

\usepackage{balance}
\usepackage{tabularx}
\usepackage[gen]{eurosym}

\usepackage{subcaption}

\usepackage{lipsum} 

\usepackage{soul}
\setstcolor{red}

\begin{document}
\title{Automating Environment Configuration and Execution in Hardware-Dependent Test Suites: An Empirical Study}

\author{Matheus Lopes\inst{1}\thanks{Corresponding author.}\orcidID{0009-0004-3998-1536}\\
Breno Miranda\inst{1}\orcidID{0000-0001-9608-9393}}
\authorrunning{M. Lopes and B. Miranda}
\institute{
Federal University of Pernambuco, Recife, PE, Brazil\\
\email{\{msl4,bafm\}@cin.ufpe.br}
}

\titlerunning{Hardware-Dependent Test Automation: An Empirical Study}
\maketitle              \begin{abstract}
Mobile devices have become an integral part of modern life, supporting a wide range of daily activities. Among their various functionalities, mobile photography has seen substantial growth, while these devices are increasingly used as productivity and work tools. In particular, Android-based mobile devices need to pass the Camera Image Test Suite (ITS), a framework part of the Compatibility Test Suite (CTS) Verifier, which is specifically designed for camera validation, before deployment. 
The ITS framework evaluates images captured by Android devices to ensure they meet expected characteristics and comply with predefined image quality and correctness criteria. The tests require a physical setup and are typically executed manually or semi-automatically. Many of these tests must be precisely aligned with calibration charts or specific target images and performed under controlled illumination levels. 
However, these environmental conditions can lead to test failures, requiring significant effort for reconfiguration and repeated execution. Our work proposes an approach to improve the Camera ITS executions, focusing on current limitations, making it possible to orchestrate environmental control, including lighting conditions, perform automated retries with adaptive adjustments, and generate comprehensive reports. 

The proposed approach enables automated testing and significantly reduces operational costs compared to manual execution, achieving approximately 53\% reduction in execution time. A preliminary industrial deployment demonstrates that our strategy improves test reliability and efficiency while substantially reducing the need for human intervention.

\end{abstract}
\section{Introduction}
In the context of Android mobile software development and testing, ensuring device compatibility requires adherence to the Android Compatibility Program defined by Google~\footnote{Android Compatibility Program Overview: \href{https://source.android.com/docs/compatibility/overview}{source.android.com}}. This program establishes three core requirements: (i) adopting the Android Open Source Project (AOSP); (ii) complying with the Android Compatibility Definition Document (CDD); and (iii) passing the Compatibility Test Suite (CTS).
The CTS~\footnote{CTS Overview: \href{https://source.android.com/docs/compatibility/cts}{https://source.android.com/docs/compatibility/cts}} provides a comprehensive framework for validating device compliance through a combination of automated and manual testing tools. Google recommends integrating CTS into continuous integration and delivery (CI/CD) workflows~\footnote{What is CI/CD?\url{https://about.gitlab.com/topics/ci-cd/}} to ensure ongoing compliance throughout the development lifecycle. The suite encompasses multiple components, including automated test execution and orchestration, as well as manual verification procedures. 

Manual testing within the CTS is conducted using the Compatibility Test Suite Verifier (CTS Verifier)~\footnote{Run CTS Verifier Tests: \href{https://source.android.com/docs/compatibility/cts/verifier}{https://source.android.com/docs/compatibility/cts}}, which includes tests requiring human intervention. Among its components, the Camera Image Test Suite (ITS)~\footnote{CameraITS: \url{https://source.android.com/docs/compatibility/cts/camera-its}} provides a framework for evaluating images captured by Android devices against predefined quality and correctness criteria. These tests depend on external physical setups, including precise camera alignment and controlled illumination conditions. To facilitate execution and improve reproducibility, Google proposes the Camera ITS-in-a-box~\footnote{ITS-in-a-box: \href{https://source.android.com/docs/compatibility/cts/camera-its-box}{https://source.android.com/docs/compatibility/cts/its-box}}, which introduces partial automation through dedicated hardware and CTS Verifier scripts.

However, even with this proposal, the dependency on human intervention remains, as the scripts do not support automated retries or dynamic adjustments of lighting conditions. In many cases, test execution may stall while waiting for manual confirmation after environmental changes. Additionally, since the scripts must be executed on a Linux host, Android version updates often change package requirements, necessitating continuous host environment maintenance. Google recommends using virtual environments to manage dependencies across different Android versions; however, managing multiple environments can add complexity when working with multiple versions simultaneously.

In light of this, efforts to automate CTS Verifier tests have increased, aiming to reduce manual effort while improving execution accuracy. For instance, Albuquerque \textit{et al.}~\cite{sast_rotator_vector_automation} reported that “the proposed robotic arm demonstrated a 75\% accuracy rate, surpassing the 37\% accuracy achieved by human testers.” Furthermore, subsequent work extended this approach to an industrial setting using more robust robotic solutions~\cite{albuquerque2024abb_robot}. These initiatives can accelerate test execution and improve repeatability, enabling earlier detection of software issues that may delay or compromise the Google approval process. Such delays can significantly impact release timelines, as the approval process may take several weeks and cost over US\$ 40,000.00, as reported by Andrade \textit{et al.}~\cite{andrade2024gap}.

Considering these challenges, this work proposes AutoITS, a Docker-based~\footnote{Docker Platform:\url{https://www.docker.com}} tool that orchestrates the setup and execution of the ITS environment. The proposed solution automatically configures the host machine according to the target Android version, prepares the device under test, and executes ITS tests. It further enables automated retries by dynamically adjusting the testing environment to identify suitable conditions for successful execution. To support controlled illumination, the system integrates an Arduino-based solution~\footnote{Arduino — Open-source electronics platform: \url{https://www.arduino.cc}} combined with a lux sensor to ensure proper lighting conditions within the ITS box~\footnote{Camera ITS-in-a-Box (WFoV): \href{https://source.android.com/docs/compatibility/cts/camera-wfov-box-assembly}{https://source.android.com/docs}}, while also facilitating easier debugging of test failures. 
AutoITS aims to bridge the academia-industry technology transfer gap by focusing on research that is explicitly motivated by industrial problems, a necessary condition for ensuring that academic contributions achieve a practical impact~\cite{Greca2023CSUR}.

To evaluate our approach, we conducted experiments in a real-world development scenario using multiple devices, adapting the ITS box to enable controlled lighting conditions. The proposed solution introduces an abstraction layer for environment configuration, simplifying setup and improving reproducibility.

The main contributions of this work are:

\begin{itemize}
\item An analysis of the limitations of current Camera ITS automation approaches proposed by Google, highlighting the challenges in achieving full automation.
\item The design and implementation of AutoITS, a modular hardware-in-the-loop system that integrates containerized execution and adaptive environmental control for Camera ITS testing.
\item An experimental evaluation of the proposed approach in real-world development scenarios, demonstrating improvements in execution efficiency, reduction of human intervention, and increased test repeatability.
\end{itemize}

The remainder of this paper is organized as follows: Section~\ref{sec:background} provides background information, including a brief overview of Camera ITS tests and execution. Section~\ref{sec:autoits} describes the proposed solution, the AutoITS. Section~\ref{sec:evaluation} presents the methodology and the evaluation of our study, and Section~\ref{sec:experiments} details and discusses the results. Then Section~\ref{sec:relatedwork} considers related works and finally, Section~\ref{sec:conclusion} concludes the paper and outlines directions for future work.

\section{Background}
\label{sec:background}

\paragraph{\textbf{CTS Verifier}.}
The Compatibility Test Suite (CTS) Verifier complements CTS by providing tests that require human interaction and cannot be fully automated, such as camera, multi-device, audio quality, touchscreen, display feedback, and sensor validation tests. Google provides CTS Verifier as a set of components, including the main Verifier APK, auxiliary APKs, and scripts. To execute the tests, the application must be installed on the device under test, and Android Debug Bridge (ADB)~\footnote{Android Debug Bridge (ADB): \url{https://developer.android.com/tools/adb}} commands must be run during pre-setup~\footnote{CTS-V Tests: \url{https://source.android.com/docs/compatibility/cts/verifier}}. Some tests also require a Linux host machine with the proper environment configured; otherwise, they may fail or not execute.

The tests are organized into modules and subsets, with Camera ITS belonging to the Camera module. Verifier tests may require additional hardware or accessories. A subset is considered passed only when all its tests complete successfully, and the pass option remains unavailable until then. Therefore, if any test fails, the entire subset must be re-executed to obtain a valid passing status. Although individual tests can be run separately for debugging or environment adjustment, the full subset must still be executed again for a valid result.

\paragraph{\textbf{Camera ITS}.} 
The Camera Image Test Suite (ITS) is organized into sub-suites with approximately 90 tests for primary cameras, such as rear and front cameras, and around 20 tests for additional camera configurations~\footnote{ITS Test Descriptions: \href{https://source.android.com/docs/compatibility/cts/camera-its-tests}{https://source.android.com/docs/cts/camera-its-tests}}. When a failure occurs, the entire test set is marked as failed, requiring all tests in the set to be re-executed. This behavior increases execution time and the cost of iterative testing needed to identify a valid configuration.

Before execution, the host environment must be configured according to the target Android version and Google’s recommendations~\footnote{ITS Overview: \href{https://source.android.com/docs/compatibility/cts/camera-its}{https://source.android.com/docs/cts/camera-its}}. The standard setup starts with downloading CTS Verifier and preparing the device under test (DUT): enabling USB Debugging~\footnote{USB debugging: \href{https://developer.android.com/studio/debug/dev-options\#enable}{https://developer.android.com/studio/debug/dev-options\#enable}}, connecting the DUT to the host via USB, installing the CTS Verifier APK with ADB commands for the required pre-setup.

The host machine must then be configured with the required packages and software, including Python, Mobly, and the dependencies listed in \textit{requirements.txt}. Finally, the tester runs \textit{envsetup.sh} in the CameraITS folder to validate the Python installation, set PATH variables, and run unit tests. If no errors are reported, the environment is ready for ITS execution.

Execution can follow two paths: manual or semi-automatic. In manual mode, the tester prepares printed charts, places the DUT on a tripod, and avoids changes in lighting or movement during execution. The script prompts the tester to change scenes or setups as needed. Although most scenes can be executed manually, some require a semi-automated environment.

\begin{figure}[t]
    \centering
    \resizebox{0.77\linewidth}{!}{\begin{minipage}{\linewidth}
            \centering
            \begin{subfigure}[t]{0.3\linewidth}
                \centering
                \includegraphics[width=\linewidth]{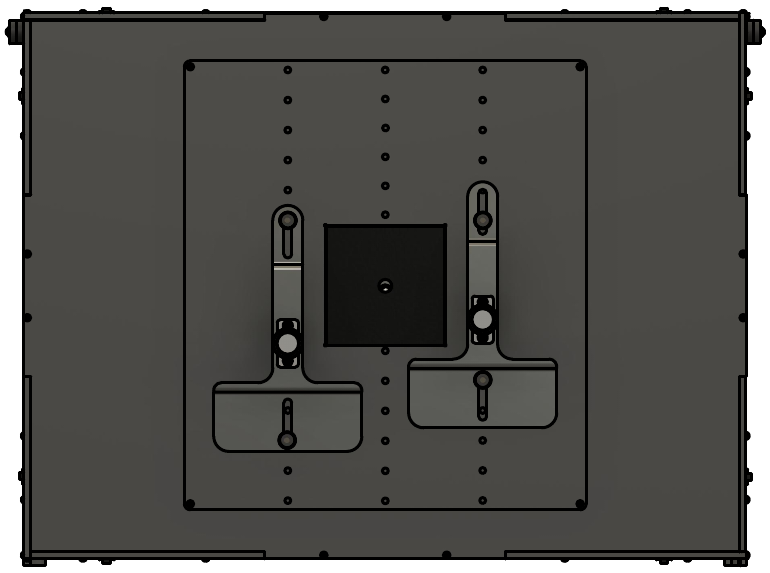}
                \caption{Phone side}
                \label{fig:device-side-its}
            \end{subfigure}
            \hfill
            \begin{subfigure}[t]{0.3\linewidth}
                \centering
                \includegraphics[width=\linewidth]{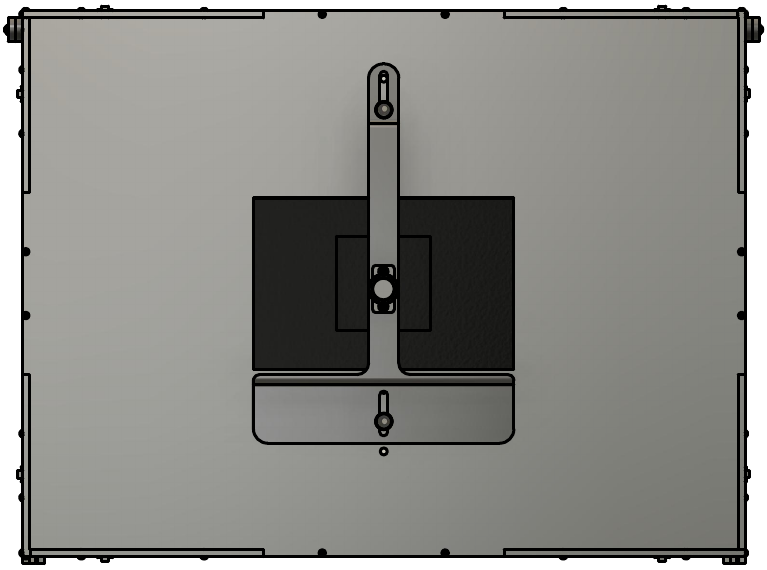}
                \caption{Tablet side}
                \label{fig:tablet-side-its}
            \end{subfigure}
            \hfill
            \begin{subfigure}[t]{0.215\linewidth}
                \centering
                \includegraphics[width=\linewidth]{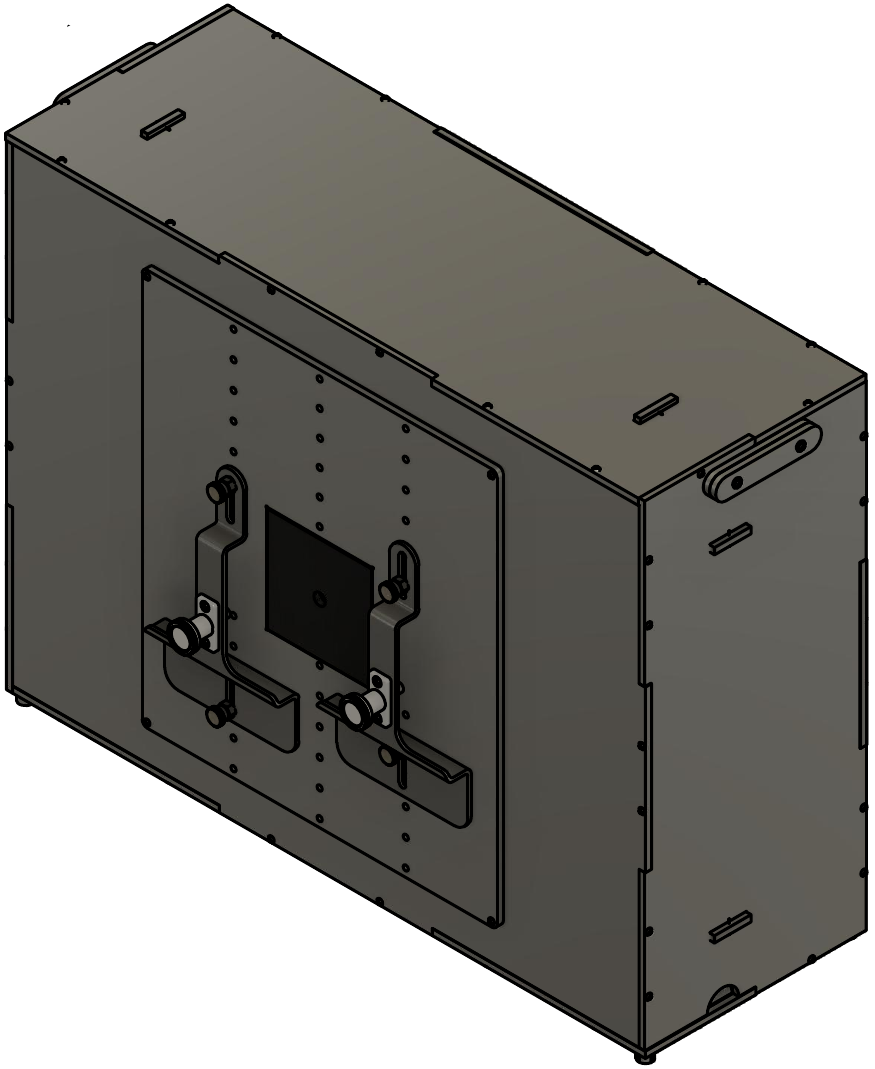}
                \caption{3D view}
                \label{fig:its-in-a-box}
            \end{subfigure}
        \end{minipage}
    }
    \caption{WFoV ITS Box}
    \label{fig:its-in-a-box-figure}
\end{figure}

Semi-automated execution uses a similar setup but requires a tablet to display and automatically change scenes. Google’s ITS-in-a-box (Figure~\ref{fig:its-in-a-box-figure})  improves reliability and efficiency, but full automation is not achieved because light control and user inputs are still required between executions. As noted by Afzal~\cite{afzal2021} human-in-the-loop dependencies increase cycle time, limit frequent execution, reduce efficiency, and may introduce fault~\cite{swebokv3}, restricting automation to specific tasks or components.
 
To run each execution type, the tester must properly update the \textit{config.yml} file with information such as DUT and tablet serial numbers, scene name, and camera under test. Any change in execution mode, from automatic to manual or from full execution to an individual test, requires updating this file; otherwise, the execution may run incorrectly or fail.

After completing the required setup steps, ITS tests are executed through the Python command \textit{python tools/run\_all\_tests.py}. This command supports additional arguments, such as the target camera and test scenes. During execution, test status information is displayed, and, once completed, results are reported both in the terminal and in the CTS Verifier application.

\paragraph{\textbf{ITS-in-a-box}.}
To support Camera ITS execution, tests should be performed using an ITS box, as illustrated in Figure~\ref{fig:its-in-a-box}. The device under test (DUT) is placed on the front mount (Figure~\ref{fig:device-side-its}) with the tested camera facing the box interior, while the tablet is placed on the rear mount (Figure~\ref{fig:tablet-side-its}), with its display also facing inward. Both devices must be connected to the host machine via ADB for command execution and test orchestration. 

The ITS box includes internal LED strips to provide controlled illumination. However, external light sources may still affect results by introducing distortions, reflections, and inconsistencies in image capture. Some tests also require a completely dark environment, without built-in LEDs or external light sources, making strict illumination control necessary.

Google provides design specifications for building an ITS-in-a-box, usually based on a laser-cut plastic enclosure. Alternatively, certified vendors offer ready-made systems costing over US\$1,100.00, excluding shipping and customs fees~\footnote{ITS-in-a-Box (Rev2): \href{https://www.jftcoltd.com/en/shop/android-its-its-rev2-5}{https://www.jftcoltd.com/en/shop/its-rev2}}.

Before execution, the setup must be calibrated, including device alignment, distance, and illumination levels, to ensure valid results. Even small variations in lighting or positioning may lead to inconsistent or invalid outcomes, showing the sensitivity of ITS tests to environmental conditions. Although the ITS box provides a controlled physical environment, it does not eliminate manual intervention during setup and execution. These limitations highlight the need for integrated and adaptive solutions that automate both environmental configuration and test execution, improving consistency and repeatability~\cite{swebokv3}.

\section{AutoITS}
\label{sec:autoits}
\begin{figure}[t]
    \centering
    \begin{subfigure}[t]{0.53\linewidth}
        \centering
        \includegraphics[width=\linewidth]{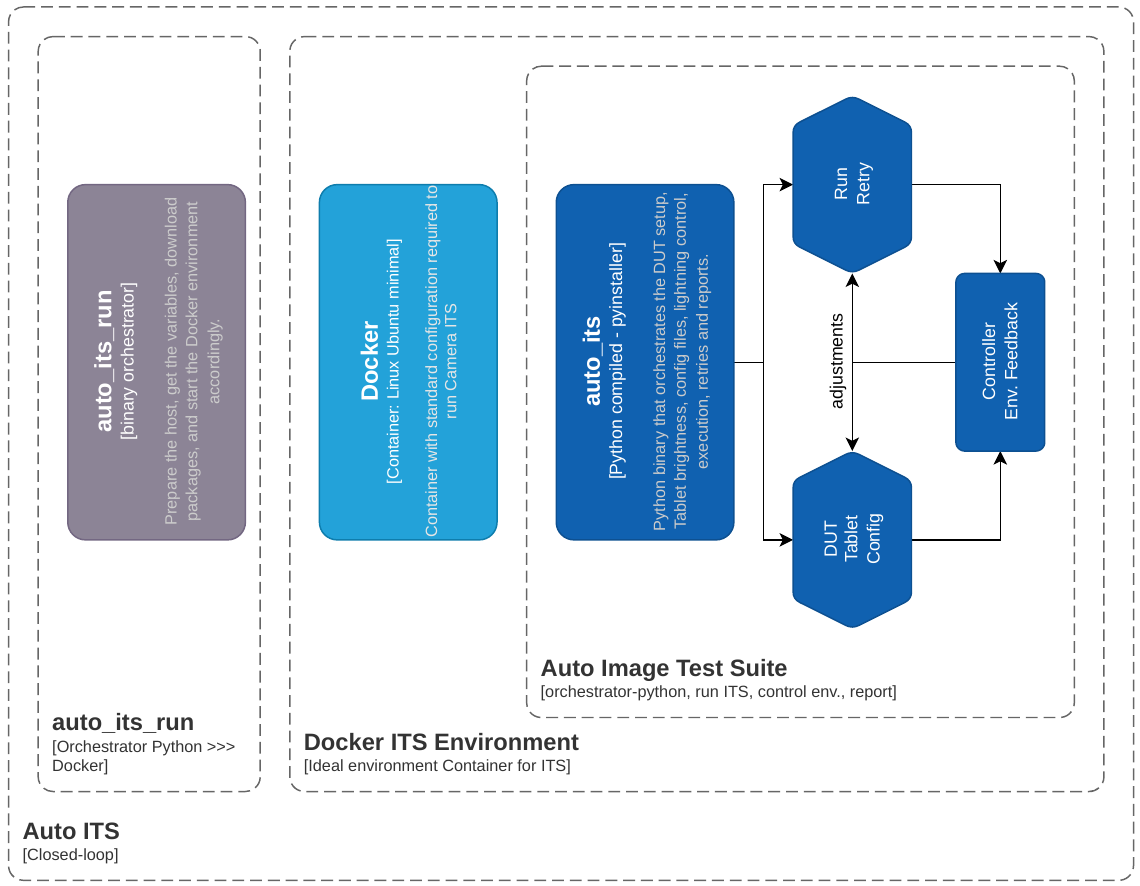}
        \caption{AutoITS simplified architecture}
        \label{fig:auto_its_flow}
    \end{subfigure}
    \hfill
    \begin{subfigure}[t]{0.45\linewidth}
        \centering
        \includegraphics[width=\linewidth]{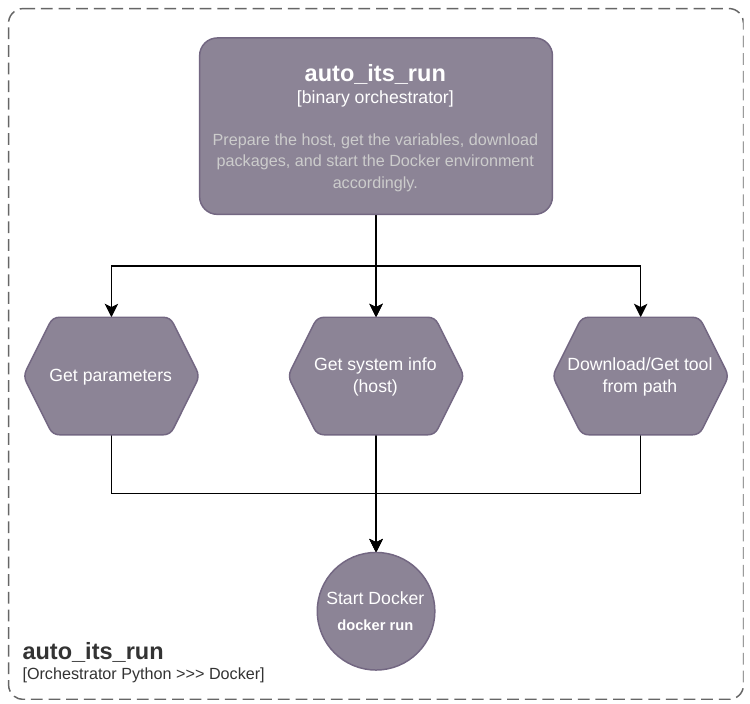}
        \caption{Docker runner architecture}
        \label{fig:auto_its_run_flow}
    \end{subfigure}
\caption{AutoITS workflows}
    \label{fig:autoits_flows}
\end{figure}

\begin{figure}[h]
    \centering
    \resizebox{0.8\linewidth}{!}{\begin{minipage}{\linewidth}
            \centering
            \begin{subfigure}[t]{0.285\linewidth}
                \centering
                \includegraphics[width=\linewidth]{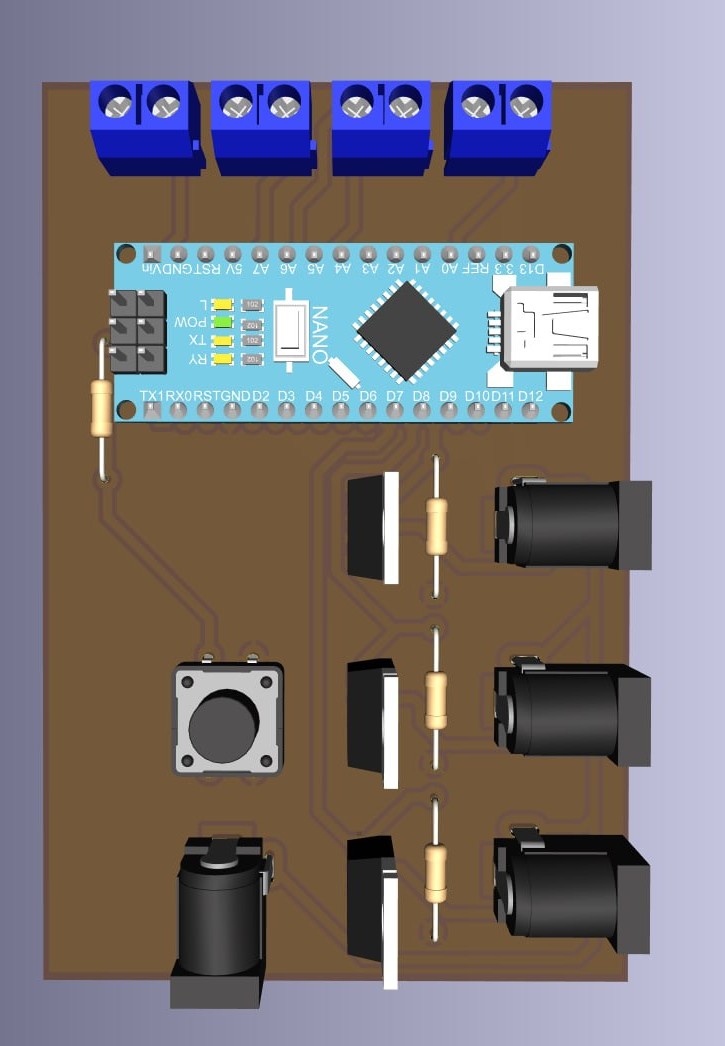}
                \caption{3D model PCB}
                \label{fig:controller_board_3d_90graus}
                
            \end{subfigure}
            \hfill
            \begin{subfigure}[t]{0.3\linewidth}
                \centering
                \includegraphics[width=\linewidth]{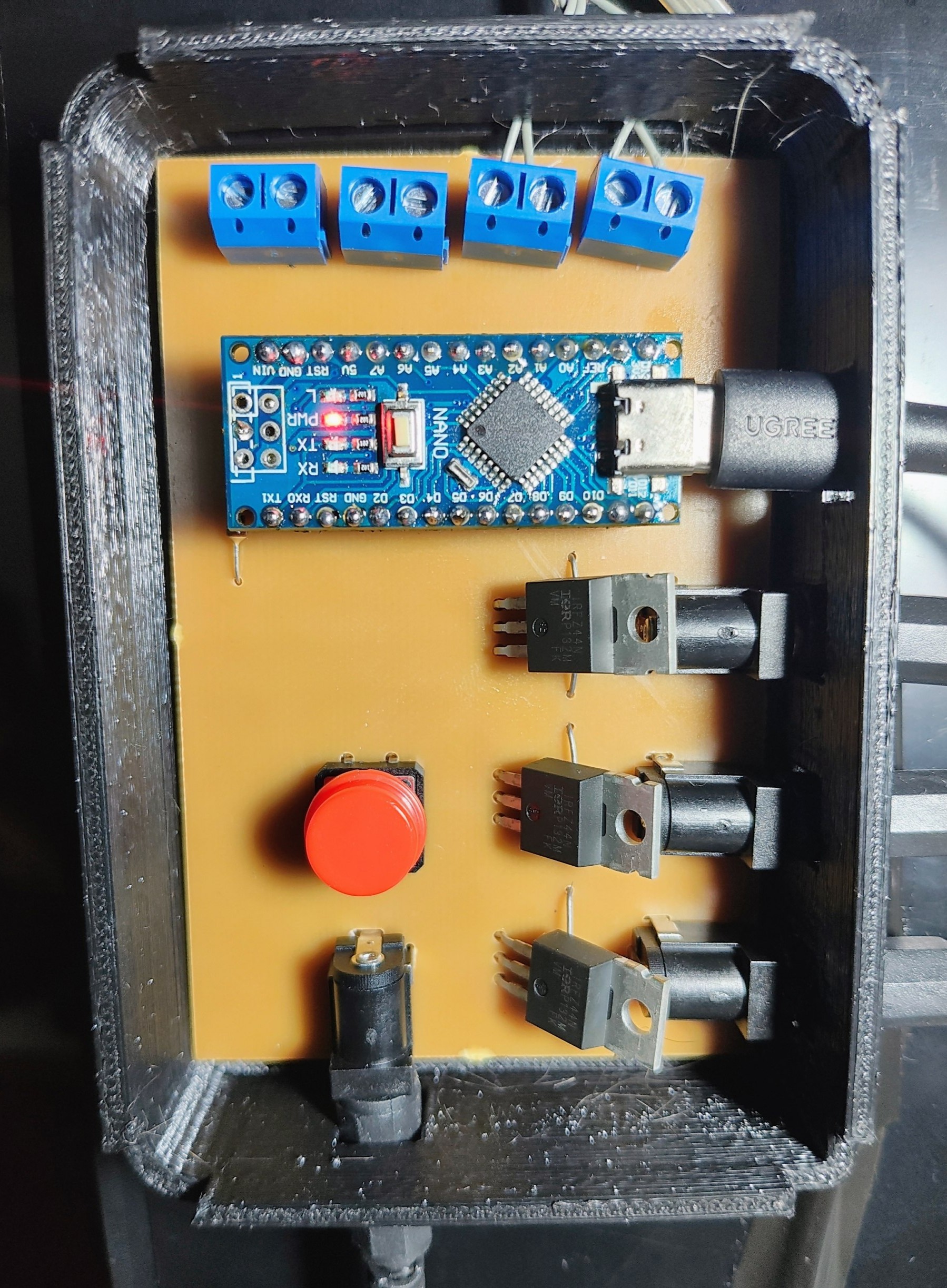}
                \caption{PCB inside cover}
                \label{fig:controller_board_real_cropped}
            \end{subfigure}
            \hfill
            \begin{subfigure}[t]{0.31\linewidth}
                \centering
                \includegraphics[width=\linewidth]{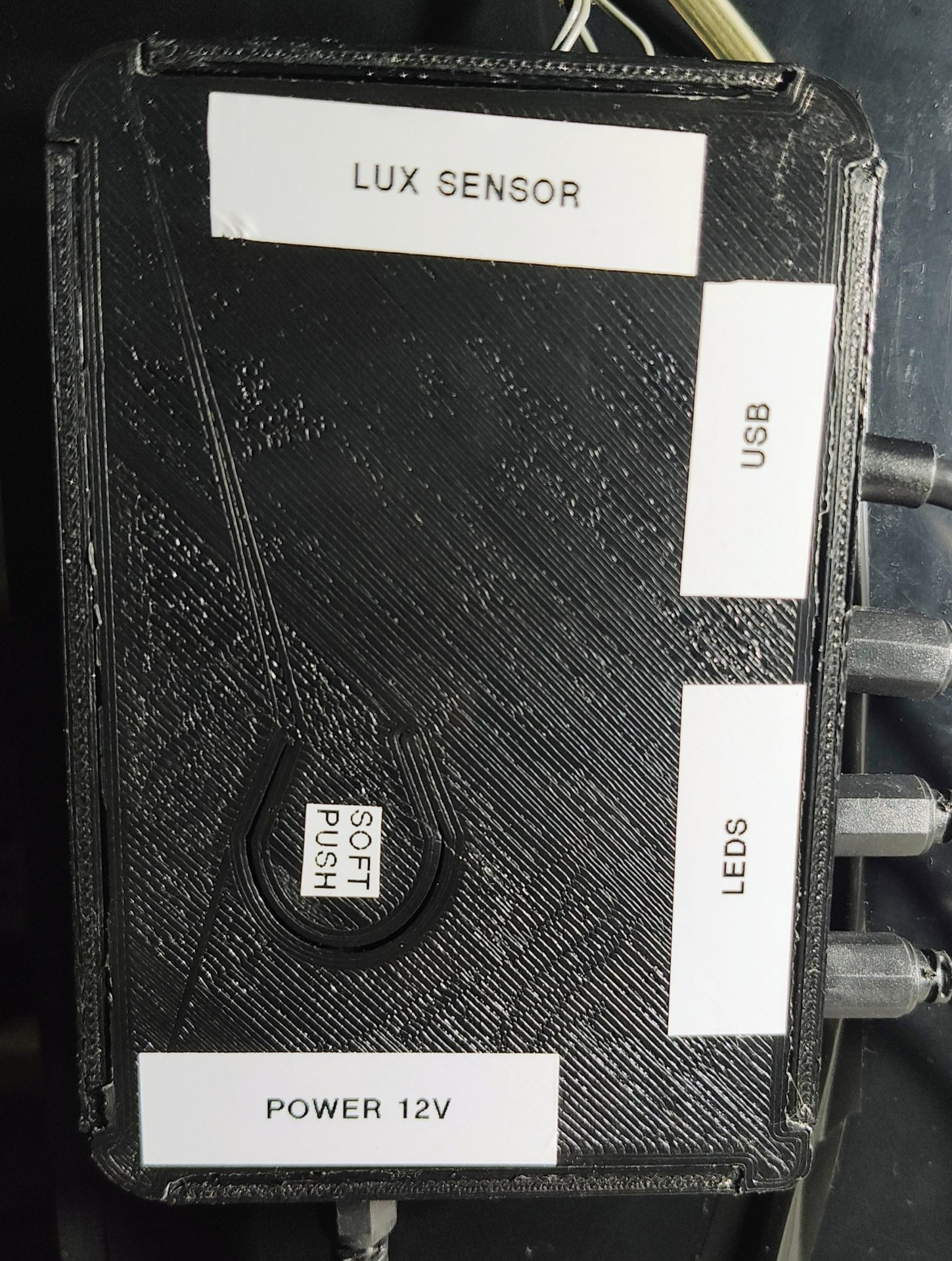}
                \caption{Cover and labels}
                \label{fig:controller_board_cover_cropped}
            \end{subfigure}
        \end{minipage}
    }
    \caption{AutoITS Controller}
    \label{fig:auto-its-controller}
\end{figure}

AutoITS is a closed-loop system designed to automate Camera Image Test Suite executions, as illustrated in Figure~\ref{fig:auto_its_flow}. It orchestrates test execution, monitors outcomes, and dynamically adjusts environmental conditions to improve reliability and reduce manual intervention. The system follows a modular hardware-in-the-loop architecture, combining an Arduino-based control module (Figure~\ref{fig:auto-its-controller}), a containerized ITS environment, and a Python-based orchestration layer.

The approach addresses key limitations of manual ITS execution, mainly the reliance on human intervention for environment configuration and test retries. AutoITS continuously analyzes test results and triggers adaptive actions, such as adjusting illumination conditions and re-executing tests after identifying suitable environment settings. Each component has a specific role: the \textit{auto\_its\_run} layer manages Docker initialization and setup, the containerized environment ensures reproducibility and isolation from the host, the \textit{auto\_its} layer manages the execution flow, and the hardware module controls environmental conditions.

Unlike conventional Camera ITS-in-a-box execution, AutoITS supports automated and adaptive retries, reducing the need for manual full re-execution. This improves repeatability, reduces execution time, and minimizes operational effort.

\paragraph{\textbf{Architecture}.} 
The system architecture comprises multiple layers: a Docker-based ITS environment, a host-side orchestrator, and hardware components for environmental control. The approach uses a Python script compiled with PyInstaller~\footnote{PyInstaller Documentation: \url{https://pyinstaller.org/en/stable/}}, executed from the host terminal to receive command-line arguments, start the Docker-based ITS environment, and launch the container with the proper parameters, as shown in Figure~\ref{fig:auto_its_run_flow}.

The Docker image is based on Ubuntu 24.04 Minimal~\footnote{Minimal Ubuntu: \url{https://wiki.ubuntu.com/Minimal}}. Its Dockerfile defines only the common configuration and folder structure, while the remaining setup is performed after receiving the \textit{docker run} parameters, according to the target Android version. Once initialized, the container provides an interactive command line with most required setup steps already configured.

After Docker initialization, the tester can execute Camera ITS tests using \textit{auto\_its run <param>}, specifying the camera under test, the number of retries, and whether interactive lighting control is enabled.

The system then identifies the devices connected to the host, allowing the user to select the device under test (DUT) and the tablet used for the chart. Based on the provided parameters, it creates a workflow that includes run tracking, DUT setup, configuration file updates, and test execution. During execution, lighting conditions are dynamically adjusted according to the Camera ITS script requirements, as shown in the Algorithm~\ref{alg:autoits}.

After execution, test results are analyzed to identify failures. A retry strategy is applied, re-executing each failed test independently under different environmental conditions. The default strategy performs a combinatorial search over five brightness levels and multiple lighting configurations, resulting in up to 40 attempts per failed test. When a valid configuration is found, the corresponding scene (subsuite) is re-executed with the identified parameters. This process may resolve the failure or reveal additional failing tests, with the number of retries playing an important role in such cases.

\begin{figure}[h]
    \centering
    \includegraphics[width=\textwidth]{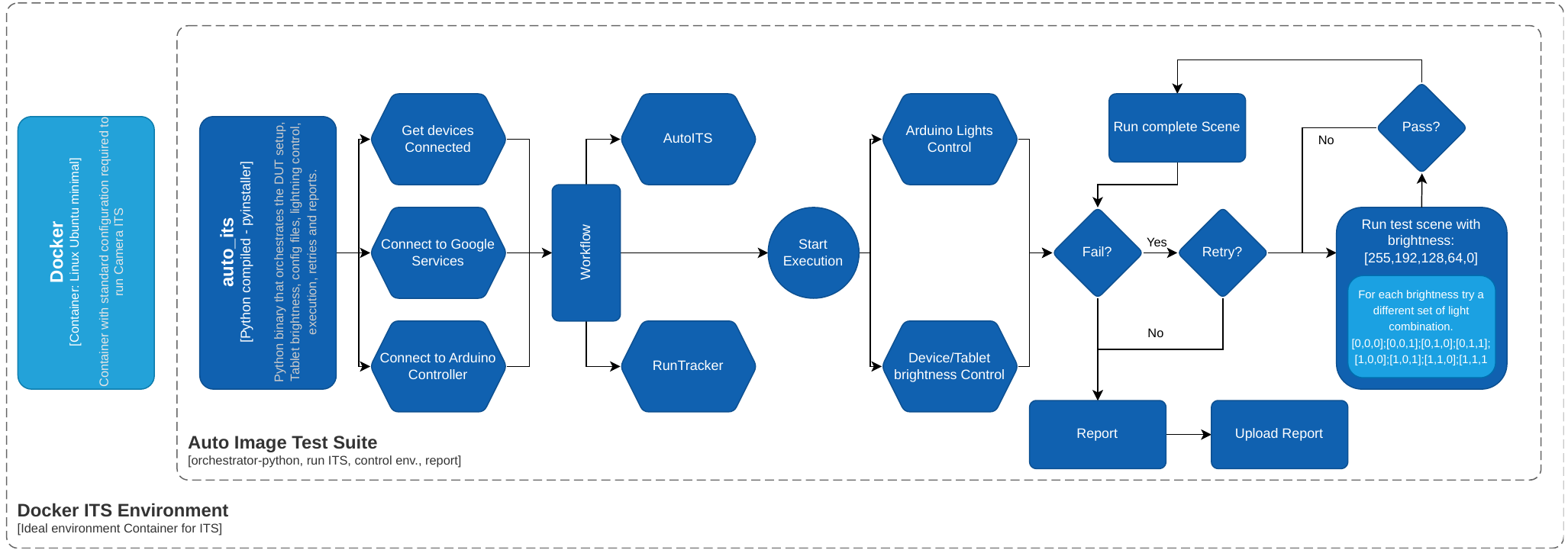}
    \caption{AutoITS descriptive architecture}
    \label{fig:auto_its_descriptive_flow}
\end{figure}

Finally, execution data, including reports, logs, and configuration parameters, are stored with the CTS Verifier results on the test device. The results are also uploaded to Google Sheets, while compressed logs are stored in Google Drive for further analysis. The overall workflow is illustrated in Figure~\ref{fig:auto_its_descriptive_flow}.

\begin{algorithm}[t]
\scriptsize
\caption{AutoITS execution and adaptive retry workflow}
\label{alg:autoits}
\begin{algorithmic}[1]
\Require Camera id, maximum retries, lighting control mode
\Ensure ITS results, logs, reports, and environment parameters

\State Initialize Docker-based ITS environment (\textbf{auto\_its\_run})
\State Initialize execution (\textbf{auto\_its})
\State Detect devices connected to the host machine
\State Select DUT and tablet chart device
\State Configure DUT and update ITS configuration files
\State Execute Camera ITS tests
\State Collect reports and logs
\State Identify failed tests

\ForAll{failed test $t$}
    \ForAll{brightness level $b$}
        \ForAll{lighting configuration $l$}
            \State Apply tablet brightness $b$
            \State Apply lighting configuration $l$
            \State Re-execute failed test $t$
            \If{$t$ passes}
                \State Store successful parameters $(b,l)$
                \State Re-execute corresponding scene/subsuite
                \State \textbf{break}
            \EndIf
        \EndFor
    \EndFor
\EndFor

\State Store execution data with CTS Verifier results
\State Upload summary results to Google Sheets
\State Upload compressed logs to Google Drive

\end{algorithmic}
\end{algorithm}

\paragraph{\textbf{Control Hardware}.} An Arduino-based system is responsible for controlling lighting conditions and providing feedback, as illustrated in Figure~\ref{fig:auto-its-controller}. A Printed Circuit Board (PCB) (Figure~\ref{fig:controller_board_3d_90graus}) was developed to integrate an Arduino Nano board with three IRFZ44N MOSFET transistors to control LED strips, a 12-volt 3A power supply, a GY-30 lux sensor, and a push button for manual control when the AutoITS system is not in use.

The control hardware is responsible for regulating the illumination inside the ITS box and enabling adaptive adjustments during test execution, according to the Camera ITS scripts' needs, such as turning off all lights to execute a subsuite that requires no brightness in the environment. The Arduino communicates with the host machine via a serial interface using pySerial~\footnote{pySerial - Python Serial Port Extension:
	\url{https://pyserial.readthedocs.io/}}, allowing the orchestration layer to dynamically control lighting conditions and retrieve illumination measurements. The LED strips are driven through MOSFET-based switching circuits, enabling precise control of illumination intensity.

Additionally, the GY-30 lux sensor provides real-time feedback on lighting conditions, as well as a median of the last 2 minutes of measurement, supporting the closed-loop operation of the system. Figure~\ref{fig:controller_board_real_cropped} shows the assembled PCB with all connections, while Figure~\ref{fig:controller_board_cover_cropped} presents the enclosure and labeling.

\section{Evaluation}
\label{sec:evaluation}

This study aims to investigate an alternative approach for executing Camera ITS-in-a-box tests, evaluating its applicability in real-world development scenarios. To this end, six different smartphones were selected, covering a range of device tiers, camera resolutions, and hardware configurations, including variations in the number and types of camera modules.

A modified WFoV ITS box setup was employed, incorporating three LED strips, a lux sensor, and a custom control hardware module (Figure~\ref{fig:auto-its-controller}) to enable programmable and adaptive illumination control. Different execution modes were considered, including \textit{full\_run}, \textit{scene\_run}, and \textit{scene\_retry\_run}, resulting in a total of over 2,000 executed tests.

To improve verifiability and transparency, our artifacts are available on Zenodo \cite{lopes_2026_20708775}, enabling independent replication.

\subsection{Research Questions}
To evaluate the effectiveness of AutoITS in tackling the limitations of manual Camera ITS-in-a-box execution, we define a set of research questions focusing on execution efficiency, reduction in human intervention, and improvement of test repeatability. The research questions are defined as follows:

\noindent \hspace{1em} \textbf{RQ1} To what extent does AutoITS reduce Camera ITS execution time?

\noindent \hspace{1em} \textbf{RQ2} How does AutoITS reduce human intervention during test execution?

\noindent \hspace{1em} \textbf{RQ3} How does automated environmental control affect test repeatability?

\noindent \hspace{1em} \textbf{RQ4} How effective is combinatorial search in recovering failed tests?

\noindent
RQ1 assesses the reduction in execution time compared to the standard Camera ITS-in-a-box approach. RQ2 analyzes the extent to which AutoITS reduces human intervention during both standard execution and retry processes. RQ3 investigates the impact of automated environmental control on the repeatability of test results. Finally, RQ4 evaluates the effectiveness and efficiency of the default combinatorial search strategy in identifying valid configurations, as well as its associated time cost.

\subsection{Experimental Setup}

\paragraph{\textbf{Test Devices Selection}.} Six smartphones were selected, ranging from high-end to entry-level, with diverse hardware characteristics, including camera configurations, processors, memory, and displays. This diversity supports broader evaluation by capturing different failure conditions, execution behaviors, and performance variations.

Failure analysis showed that additional modules had an approximate failure rate of 3\%, while main cameras had a lower rate of about 1.9\% across all tests. This reinforces the need for automated and adaptive testing approaches for heterogeneous hardware configurations.

Devices were categorized as follows: one high-tier device with 50 MP front/rear cameras and additional modules, two mid-tier devices with 50 MP rear and 32 MP front cameras, one mid-tier device with 50 MP and 60 MP cameras, and one low-tier device with 50 MP and 16 MP cameras. Devices with additional camera modules execute fewer tests per module, reducing per-camera execution time; however, multiple modules increase overall execution time.

These differences affect comparability, since camera configurations yield distinct coverage and execution profiles. Therefore, variations in module number, camera type, and environmental settings should be considered when analyzing execution time and failure rates across devices.

\paragraph{\textbf{ITS Box Configuration}.} The conventional ITS box consists of a plastic CAD-cut part with one LED strip inside, powered directly through a wall power supply, with no support for dynamic control. Google's recommendation is to have at least 100--300 lux inside the box. Any configuration lower than this is too dim and can lead to failures. 
Our approach extends this setup by incorporating two additional LED strips and a higher-capacity power supply, ensuring stable illumination and the required lux range. Furthermore, this setup also enables evaluating whether higher illumination levels can improve tests reaching pass more easily without needing many retries. To provide dynamic control and real-time illumination feedback, an Arduino-based controller was developed for this application. 
\paragraph{\textbf{Execution Configuration}.} The AutoITS orchestrator manages the execution workflow through multiple run modes, including \textit{full\_run} (executes all ITS scenes), \textit{scenes\_run} (executes a specific scene or subset), \textit{scenes\_retry\_run} (re-executes failed scenes), and \textit{retry\_run} (re-executes individual tests). Each mode performs a specific type of execution and requires different configuration parameters, which are automatically adjusted by the orchestrator. 
The workflow starts with either \textit{full\_run} or \textit{scenes\_run}, while the remaining modes are invoked as needed. When failures occur, the corresponding scenes and tests are stored for later re-execution. Each failed test is then processed by a retry strategy, either the default combinatorial search or the RAG-inspired search. After the test passes or all retries are exhausted, the related scene is re-executed using the valid configuration found, or the default configuration if none is identified.

\paragraph{\textbf{Combinatorial Search Strategy}.} This is the default search strategy in AutoITS, as illustrated in Figure~\ref{fig:auto_its_descriptive_flow}. It identifies suitable environmental configurations for failed tests by exploring combinations of ITS box LED states and five predefined tablet chart brightness levels. For each brightness level, eight lighting conditions are tested, ranging from all LEDs off to all LEDs on, following a binary pattern.
Thus, the strategy performs up to 40 attempts. In the worst case, a valid configuration may only be found on the 40th attempt. Despite this computational cost, the approach enables systematic data generation, which can later support alternative strategies or help identify recurring failure patterns.
Compared with manual retries, this strategy abstracts environment configuration, including configuration file updates and low-level hardware interactions, without requiring human intervention. However, when failures are caused by software issues, execution time may increase because all configurations may be evaluated without finding a successful one.

\paragraph{\textbf{RAG-inspired Search Strategy}.} 
We adopt a Retrieval-Augmented Generation (RAG)-inspired approach~\cite{rag_paper}
to identify suitable environmental configurations from previously collected execution data. By retrieving configurations from past successful executions and prioritizing the most frequent ones, this strategy reduces the number of retries and the overall execution time.
After each execution, results are uploaded to Google Sheets at two granularity levels: one table aggregates run modes and configurations, while another stores test-level data, including status, failure reason, and execution settings. These sources are combined into a \textit{corpus.json} file, which is a contextual input for the RAG-inspired strategy.
Although this approach reduces execution time, it does not replace the combinatorial search. Since it can only retrieve configurations that previously led to successful test or scene executions, an alternative retry strategy is still required when no prior valid configuration is available.

\subsection{Experimental Procedure}

The selected devices were used to perform at least two full executions (\textit{full\_run}) with AutoITS and the modified ITS box, allowing at most one retry for failures under the same environmental conditions.

The execution flow followed Figure~\ref{fig:auto_its_descriptive_flow}. First, the tester selected the device under test and the tablet chart. Then, the orchestrator executed all steps, running the scenes while dynamically changing lighting conditions through commands sent to the controller, as described in Section~\ref{sec:autoits}. Failed tests were stored and later re-executed using the default combinatorial search strategy to identify valid configurations.

Full and scene-specific executions used the \textit{run\_all\_tests\_.py} script from the Camera ITS framework. This script receives the target camera as input and handles chart changes, scene execution calls, partial terminal reports, and result upload to the device under test (DUT).

During execution, AutoITS collected data from failed tests, including the corresponding scene and log paths containing failure information, which were used in the retry phase. Following the combinatorial search, retries executed the \path{tests/scene_name/test_scene_failed.py}
script with additional arguments specifying the camera and modified configuration file.

After searching all failed tests, the scene retry phase was executed. Using the valid configuration found, the workflow invoked \textit{scene\_retry\_run}, which uses the same script as the full run with additional parameters specifying the scene name. Once completed, Camera ITS reported the results on the DUT, while AutoITS compressed the logs and uploaded the report data to Google Sheets.

The data uploaded to Google Sheets were used for further analysis and comparison. Across 12 executions, more than 2,000 tests were performed on main and extra cameras, resulting in more than 1,500 passes and over 100 failures, with a pass rate above 93\%. The average execution time was 134 minutes. These reports were compared with conventional Camera ITS-in-a-box execution in a real-world development scenario without abstraction layers, which presented an average execution time of approximately 260 minutes.

\section{Results and Discussion}
\label{sec:experiments}

\subsection*{RQ1: To what extent does AutoITS reduce Camera ITS execution time?}

In this study, we analyzed 12 AutoITS executions, with an average full execution time of 134 minutes across all cameras. This time includes pre-setup, evaluation, re-runs, and configuration file updates, rather than only the test execution itself. In conventional ITS execution, finding a valid configuration is costly because failures require manual log inspection, parameter adjustment, and re-execution. This process involves several manual steps, which may introduce errors or increase the time needed to understand and reproduce the issue.

In a real-world development scenario, manually retrying one scene took around 30–-45 minutes while covering fewer than 40 combinations. In contrast, AutoITS covers all combinations in approximately 15–35 minutes, depending on test execution time and device characteristics. Compared with conventional ITS-in-a-box execution, which typically takes 260 minutes for devices with extra cameras and 220 minutes for devices with only main cameras, AutoITS reduces execution time by approximately 48\% and 53\%, respectively. This improvement is mainly due to automated setup and retry processes, which reduce manual intervention and enable dynamic, continuous execution.
 
\begin{tcolorbox}[
    colback=gray!10,
    left=3pt,
    right=3pt,
    top=3pt,
    bottom=3pt
]
\textbf{Answer to RQ1:} AutoITS reduced the execution time by approximately 53\% compared to the conventional approach, achieving an average execution time of 134 minutes per full run. However, it can spend a large amount of time in case of a large number of real failures, even though by collecting all logs and improving the robustness of a bug report, a human could stop running earlier.
\end{tcolorbox}

\subsection*{RQ2: How does AutoITS reduce human intervention during test execution?}

Before execution, testers must download and install the CTS Verifier APK, configure the DUT and host machine, prepare the ITS box environment, and start the tests. In conventional execution, they must also monitor the process and interact when needed to in order to speed up the run's completion.

When failures occur, testers need to inspect the cause, adjust light conditions, tablet chart brightness, or configuration files, and then re-execute the tests. After execution, logs stored in /tmp/ must be manually retrieved; if they are forgotten, re-execution may be required, increasing the effort that could otherwise be used for other tasks.

Additionally, failures may happen from an incorrect host setup, missing required packages, or Python dependency issues. Since failure logs do not always clearly indicate whether the cause is related to the software, device, or host configuration, invalid bugs may be reported, requiring extra effort, analysis, and retesting by both development and test teams.

AutoITS reduces this intervention by encapsulating most pre- and post-execution steps in a modular system (Figure 2a), managing package download through log reporting, as illustrated in Figures 2b and 4. Docker also ensures a consistent test environment, improving replicability and repeatability. As a result, human intervention is mainly limited to preparing the device with the required software, enabling debugging options, placing it in the ITS box, and starting the scripts.

\begin{tcolorbox}[
    colback=gray!10,
    left=3pt,
    right=3pt,
    top=2pt,
    bottom=3pt
]
\textbf{Answer to RQ2:} AutoITS reduced the human intervention on all phases of the testing, following Google's recommendation: Device Setup, Host setup, Scene setup. In addition to this, the failure report and analysis are easier and complete due to full information with different granularity being provided.   
\end{tcolorbox}

\subsection*{RQ3: How does automated environmental control affect test repeatability?}

Manual environmental control can introduce variations in lighting conditions and tablet chart brightness, leading to inconsistent results across executions, especially when different testers or environments are involved. If execution settings are not documented, reproducing failures becomes difficult or nearly impossible

AutoITS improves repeatability by applying the same environmental conditions in the same order for every execution. Its architecture standardizes the execution flow and stores run data for later analysis and reuse, including by the RAG-inspired retry strategy, which can prioritize configurations that previously led to successful executions.

For one selected device, most tests passed under the default configuration, with all LED strips enabled and tablet brightness set to 192. However, some tests required non-default conditions: 69 tests passed with all LEDs disabled and brightness at 192, while 76 passed only when brightness was increased to 255. These results show that different tests may require different illumination settings, reinforcing the need for adaptive environmental control while also demonstrating consistent pass rates under non-default configurations.

For \textit{scene1\_3}, the default configuration failed 10 times, while the configuration with all LEDs disabled and brightness set to 192 passed 10 times. Since this valid configuration was consistently found on the 10th of 40 possible attempts, the results indicate that automated environmental control improves repeatability by systematically identifying and reproducing suitable test conditions.

In addition, observing the behavior of the \textit{scene1\_3} on different combinations for one of the selected devices. Under default conditions: all LEDs on and brightness set to 192, the scene failed 10 times, passing 10 times with all lights disabled and brightness set to 192. Being a consistent result retry, since the suitable configuration is found on the 10th out of 40th attempts.

\begin{tcolorbox}[
    colback=gray!10,
    left=3pt,
    right=3pt,
    top=2pt,
    bottom=3pt
]
\textbf{Answer to RQ3:} AutoITS ensures stable and reproducible outcomes by the automated environmental control, which improves test repeatability by ensuring consistent execution conditions since it follows the same approach and flow. The tests executed under identical configurations produced consistent results across multiple runs. 
Manual execution using strong documentation can improve the repeatability. However, it will still be dependent on other key factor as the host environment setup.   
\end{tcolorbox}

\subsection*{RQ4: How effective is combinatorial search in recovering failed tests?}

When no previous data is available, the combinatorial search strategy is essential for collecting configuration data and exploring possible execution scenarios before classifying a failure as real and opening a bug report. As shown in RQ3, the results are consistent, since all failed tests from \textit{scene1\_3} passed after changing the environment, improving repeatability. Although some tests require longer execution times, this cost is expected in worst-case scenarios, where the strategy may need up to 40 attempts to find a valid configuration. Still, this exploration is necessary to ensure that all combinations are evaluated before reporting a failure.

Overall, combining the combinatorial search with an alternative retry mechanism, such as the RAG-inspired strategy, improves system robustness. The combinatorial search generates valid configuration data, which can later be used by the RAG-inspired approach to prioritize previously successful configurations. If the RAG-inspired mechanism cannot identify a valid configuration, the combinatorial search remains available as a fallback to ensure full coverage.

In the experiment, more than 1,500 tests passed and over 100 failed, resulting in a pass rate above 93\%. Part of the initially failed tests passed after re-execution with a suitable environmental configuration found through the search strategy. Historical data showed that 69 tests passed only on the 10th attempt of the default search. Considering a median execution time of 50 seconds per test, reaching a valid configuration may take over 8 minutes. In contrast, the RAG-inspired strategy retrieves the five most frequent valid configurations in approximately 35 seconds and would take around 4 minutes to test them all, reducing the time needed to identify suitable execution conditions.

\begin{tcolorbox}[
    colback=gray!10,
    left=3pt,
    right=3pt,
    top=2pt,
    bottom=3pt
]
\textbf{Answer to RQ4:} AutoITS combinatorial strategy ensures data generation and coverage to all available scenarios. However, it has a high computational cost in the worst-case scenarios. Besides that is a strong ally to other search mechanisms, such as the RAG-inspired.  
\end{tcolorbox}

\section{Threats to Validity}
The main internal threat is resource contention during execution, especially CPU and disk usage, since the experiments rely on a Docker-based environment. Variations in system load and communication performance may affect execution time measurements. Instability or unexpected behavior in Camera ITS scripts, such as stalls or delays, may also introduce variability. In addition, some failures may originate from Google tools and may already be fixed in non-public development versions, affecting performance measurements and result consistency.
The main external threat concerns the generalization of the results. The experiments used six devices with specific camera configurations and hardware characteristics; therefore, the findings may not generalize to all Android devices, especially those with different camera modules or limited hardware capabilities. This threat could be mitigated by applying the approach in a larger real-world development environment. However, the selected devices were chosen due to parallelization constraints and still enabled validation of result consistency and repeatability while helping identify and mitigate issues during the study. Future work should extend the evaluation to a broader set of devices.

\section{Related Work}
\label{sec:relatedwork}

Riganelli \textit{et al.}~\cite{data_loss_detector} introduced a system to automatically detect faults that lead to user data loss by performing changes that can affect the screen and fragments on it. The paper approach indicates that ~\emph{"Moving an app to the background may cause its activities to be destroyed."}. Later, Freitas ~\textit{et al.}~\cite{Freitas2026IST} proposed a robotic framework built on top of DLD, introducing a cost-affordable robotic system to perform portrait-landscape movements, achieving 341 new data loss defects across 67 apps.

Andrade \textit{et al.}~\cite{andrade2024gap} presented a study about the Google Approval process, emphasizing the criticality of this process as well as the high costs. To enhance the efficiency of the approval, their approach achieved a 55\% reduction in Android release drops, a reduction of up to 86\% in processing time, and an increase in the number of fixed vulnerabilities. The strategies to improve time, reduce costs, and enhance internal processes play a key role in Google's processes and patterns. This work is similar to ours since it aims to improve the overall GAP layers by using an alternative approach. 

Albuquerque \textit{et al.}~\cite{albuquerque2024abb_robot} present a report using a dual-arm robot to perform a test from the Compatibility Test Suite (CTS) Verifier, Rotator Vector Crosscheck. Five different devices were used in this study, and the results were compared between manual execution and automatic accuracy. The robot solution achieved an accuracy of 85\% across 20 executions for each model.

These last two are similar to our approach in terms of automating a part of the Google Suite. However, their study relies on the accuracy of the robotics system performing a manual test.  The Data Loss Detector studies highlight the importance and effectiveness of integrating Android mobile testing techniques with robotic approaches to enhance testing capabilities and achieve broader coverage. By combining conventional software-based solutions with hardware-assisted systems, such as robots or simpler sensing devices, it becomes possible to expand the scope of testing while improving repeatability, reproducibility, and automation.

\section{Conclusion and Future Work}
\label{sec:conclusion}
The results obtained in our study demonstrate that our proposed solution of a system designed to automate the Camera Image Test Suite executions through a closed-loop approach proved to be effective in orchestrating the test suite execution, monitoring, and performing dynamic adjustments during the run. Additionally, the DUT and host setup improve reliability and reduce manual intervention, while the control system ensures consistent environmental conditions. The containerization of the test environment also plays a key role in enhancing the overall reliability of the system.
Our evaluation strategy conducted full executions with six different selected devices with specific camera configurations and hardware characteristics. Camera ITS-in-a-box was executed using the AutoITS system with a single automatic retry. We observed a reduction in execution time of up to 53\%. In addition, the pass rate of the experiments achieved over 93\% of test cases executed. 
As future work, we aim to investigate different search approaches, such as binary, random, and frontiers searches, as well as improve the RAG-inspired method. Further analyze and make available all those mechanisms. We also plan to evaluate a way of identifying Camera ITS script stalls, killing the process, and re-executing automatically, to prevent effort loss and enhance the tool's robustness. Another improvement we intend to make is to add robotic solutions to manage the device positioning on the box and the changes of orientation before starting to run another camera. It may allow an increased number of devices to be tested independently, only needing human intervention for queue definition. This direction is aligned with recent research~\cite{sbes_dataloss,Freitas2026IST} on robotic testing of mobile devices, which demonstrates that robotic systems can automate physical interactions and emulate real user behavior without modifying the application under test, improving scalability and reducing manual effort

\section*{ACKNOWLEDGMENTS}
This work was supported by the research cooperation project between Motorola Mobility Comércio de Produtos Eletrônicos Ltda (a Lenovo Company) and CIn-UFPE, and by the Brazilian National Council for Scientific and Technological Development (CNPq) under grants 315765/2023-2 and 408651/2023-7.

\clearpage
\bibliographystyle{splncs04}
\bibliography{references}

\end{document}